\documentclass[superscriptaddress,showpacs,aps,prl,10pt]{revtex4-1}
\usepackage{amssymb,bm,amsmath,amsthm,mathtools,graphicx,color,array,mathrsfs}
\usepackage[colorlinks=true,citecolor=blue,linkcolor=blue,anchorcolor=blue,urlcolor=blue]{hyperref}
\hypersetup{linktoc=all}

\allowdisplaybreaks

\newcommand{\ket}[1]{\lvert{#1}\rangle}
\newcommand{\bra}[1]{\langle{#1}\rvert}
\newcommand{\braket}[2]{\langle{#1}\vert{#2}\rangle}
\newcommand{\ketbra}[2]{\lvert{#1}\rangle\!\langle{#2}\rvert}

\newcommand{\Tr}{{\operatorname{Tr}}}
\newcommand{\re}{{\operatorname{Re}}}
\newcommand{\im}{{\operatorname{Im}}}

\newcommand{\ran}{{\operatorname{Ran}}}
\newcommand{\diag}[1]{\operatorname{diag}\left\{{#1}\right\}}

\newcommand{\rf}{\mathbb{R}}
\newcommand{\cf}{\mathbb{C}}

\newcommand{\mt}{\mathsf{T}}

\newtheorem{theorem}{Theorem}
\newtheorem{corollary}{Corollary}

\makeatletter
\@booleanfalse\titlepage@sw
\makeatother
\AtBeginDocument{\lefthyphenmin=2\righthyphenmin=3}
\begin{document}
\title{Optimal covariance matrices in three-parameter pure-state quantum estimation}
\author{Chang Niu}
\affiliation{Department of Modern Physics and National Laboratory for Physical Sciences at Microscale, University of Science and Technology of China, Hefei, Anhui 230026, China}
\author{Jingyun Fan}
\email{fanjy@sustech.edu.cn}
\affiliation{Department of Physics and Shenzhen Institute for Quantum Science and Engineering, State Key Laboratory of Quantum Functional Materials and Center for Advanced Light Source, Southern University of Science and Technology, Shenzhen 518055, China}
\affiliation{Hefei National Laboratory, University of Science and Technology of China, Hefei 230088, China}
\author{Sixia Yu}
\email{yusixia@ustc.edu.cn}
\affiliation{Department of Modern Physics and National Laboratory for Physical Sciences at Microscale, University of Science and Technology of China, Hefei, Anhui 230026, China}
\affiliation{Hefei National Laboratory, University of Science and Technology of China, Hefei 230088, China}

\begin{abstract}
In multiparameter quantum estimation, the measurements that are optimal for different parameters can be incompatible. One must then decide how to balance the precision of one parameter against that of another. The Holevo Cramér–Rao bound gives the minimum weighted mean-square error attainable for a pure state, but different choices of weights need not require different measurements. 
For pure states, we determine all positive-definite weight matrices for which a given measurement and the estimates assigned to its outcomes remain optimal. Outside this family, even reassigning the estimates cannot restore optimality. We obtain these weights from the matrix inequalities saturated at the optimal covariance. For any number of parameters, we also show that the strongest single inequality gives a lower bound of at least three quarters of the Holevo Cramér–Rao bound. This factor is sharp for three or more parameters.
Three is the smallest number of parameters for which every optimal strategy admits a continuous variation of the relative weights. When the symmetric logarithmic derivative bound is unattainable, we parametrize the entire set of optimal covariance matrices as the ridge where two parts of the covariance boundary meet. At each point, precisely one linear combination of parameters reaches its individual precision limit. The weight assigned to its estimation error can be varied without changing the optimal strategy.
We illustrate how this combination arises from optical rotation and birefringence in single-photon polarimetry. For the joint estimation of displacement and squeezing, we construct a four-outcome measurement that retains the displacement precision available for known squeezing while attaining the single-parameter precision limit for squeezing.
\end{abstract}
\maketitle
\twocolumngrid

\section{Introduction}

Consider a light field whose two quadrature displacements and
squeezing are unknown~\cite{Bressanini2024,Gaussian2026}. A measurement
designed to estimate the displacements accurately may leave little
information about the squeezing. Suppose that, after recording the
data, we decide to give the squeezing error twice its original
weight. Is the original strategy still optimal? If it is not, can we
reach the new precision limit by processing the same outcomes
differently, or must we change the measurement?

For a single parameter the quantum Cram\'er--Rao bound sets a lower
limit on the variance of a locally unbiased estimator. At a given
parameter value one can reach this limit by measuring the symmetric
logarithmic derivative (SLD). With several unknown parameters the
measurements preferred by different parameters can be incompatible.
An improvement in one estimate can then entail a loss of precision
in another. Even the variances of all the estimates taken together
can leave the choice between two strategies undecided.
For example, a negative correlation between two errors reduces
the variance of their sum and increases that of their difference.

The Holevo Cram\'er--Rao bound (HCRB)~\cite{Holevo} accounts for these
trade-offs. A weight matrix specifies the combinations of parameters
of interest and their relative importance. For pure states the
HCRB gives the smallest weighted error attainable by a measurement
on a single copy~\cite{Matsumoto,HCRB}. Varying the weight probes
different parts of the boundary of the covariance
region~\cite{Kull2020}. If two weights select the same covariance,
a strategy attaining it is optimal for both. Determining all such
weights requires knowing how the region is bounded in a neighborhood
of that covariance. In our earlier work~\cite{HCRB} we expressed the
HCRB as a maximization over a real antisymmetric matrix $Y$.
The corresponding covariance region is defined by a family of
matrix inequalities indexed by $\beta$~\cite{HCRB,YT,Yamagata},
with the SLD bound at $\beta=0$.

Maximizing the bound obtained from a single inequality gives the
maximum logarithmic derivative (MLD) bound~\cite{MLD}. For two
parameters it equals the HCRB~\cite{Hamada}. Optimal measurements
are also known for two-parameter pure-state models~\cite{Matsumoto,Yung2026}.
When several inequalities are saturated, which of them are needed
to recover the HCRB? How much precision does the strongest single
inequality leave unaccounted for?

We first identify all the saturated inequalities and their
kernels from the eigenspaces of the maximizing $iY$. We then
reverse the question. Given a covariance, which weights select
it? The kernels determine the entire family and its dimension.
If a new weight lies outside this family, even the best reassignment
of estimates to the recorded outcomes cannot restore optimality.

For three parameters the freedom has a direct interpretation. When
the SLD bound is unattainable, every positive-definite weight
selects a covariance at which the SLD constraint and one nonzero
pair $\pm\beta$ are both active. We solve the two conditions
together and find the combination of estimates whose variance
can be given a different weight without changing the measurement.
In single-photon polarimetry this combination can mix rotation
and birefringence. For a displaced squeezed number state with
equal displacement weights, it is the squeezing amplitude itself.

\section{Estimation framework}

\emph{Precision of a joint estimate.}---Let
$\rho_{\bm\theta}=\ketbra{\psi_{\bm\theta}}{\psi_{\bm\theta}}$
depend smoothly on $n$ real parameters
$\bm\theta=(\theta_1,\ldots,\theta_n)^{\mt}$. We evaluate all
quantities at an interior point $\bm\theta_0$ and write
$\rho=\rho_{\bm\theta_0}$ and $\partial_j=\partial/\partial\theta_j$.
A strategy $\mathcal S$ consists of a positive operator-valued
measure (POVM) $\{M_\omega\}$ and an estimate $\hat{\bm\theta}_\omega$
for each outcome. The outcome probabilities are
$p_\omega=\Tr(\rho M_\omega)$. Local unbiasedness requires
$\sum_\omega p_\omega\hat{\bm\theta}_\omega=\bm\theta_0$ and
$\sum_\omega\hat\theta_{j|\omega}\partial_k p_\omega=\delta_{jk}$.
Here the POVM and the assigned estimates are held fixed when
differentiating. The mean estimate thus agrees with the true
parameter to first order about $\bm\theta_0$.
The mean-square error matrix then coincides with the covariance
\begin{equation}\label{eq:covariance}
 C_{\mathcal S}=\sum_\omega p_\omega
 (\hat{\bm\theta}_\omega-\bm\theta_0)
 (\hat{\bm\theta}_\omega-\bm\theta_0)^{\mt}.
\end{equation}
For a real vector $u$, the error variance of the estimate of
$u^{\mt}\bm\theta$ is $u^{\mt}C_{\mathcal S}u$. A matrix lower bound
on $C_{\mathcal S}$ therefore limits the precision of every linear
combination of the parameters.

The information available to a measurement is determined by how
the quantum state changes with the parameters. The SLDs $L_j$
represent these changes by Hermitian operators satisfying
$\partial_j\rho=\tfrac12(\rho L_j+L_j\rho)$. In particular,
$\partial_j p_\omega=\re\Tr(\rho L_jM_\omega)$ for every measurement.
The real SLD quantum Fisher information matrix (QFIM) has entries
$J_{jk}=\Tr(\partial_j\rho L_k)$ and is assumed positive definite.
We write $\Tr(\rho L_jL_k)=(J+J_{\im})_{jk}$, with
$[J_{\im}]_{jk}=\tfrac12\Tr(\rho[L_j,L_k])$.
Thus $J_{\im}$ includes the factor $i$. For pure states the SLD
Gram matrix is four times the quantum geometric tensor. To compare
the mean commutators with the information in each direction, set
$\tilde J_{\im}=J^{-1/2}J_{\im}J^{-1/2}$. Positivity of the Gram
matrix and its conjugate gives $I_n\pm\tilde J_{\im}\ge0$.
Since $\tilde J_{\im}$ is purely imaginary and Hermitian, its
eigenvalues occur in pairs $\pm\alpha_j$ with $0\le\alpha_j\le1$,
with an additional zero for odd $n$.

The SLD quantum Cram\'er--Rao bound (QCRB)
$C_{\mathcal S}\ge J^{-1}$~\cite{Helstrom1976} is independent of
the measurement. Its origin is particularly transparent for one
unknown parameter. Applying the Cauchy--Schwarz inequality to
$\partial p_\omega=\re\Tr(\rho LM_\omega)$ gives
$\sum_{\omega:p_\omega>0}(\partial p_\omega)^2/p_\omega
\le\Tr(\rho L^2)=J$. Measuring in the eigenbasis of $L$
attains this upper bound on the classical Fisher information.
The classical Cram\'er--Rao inequality then gives the variance
bound $1/J$. With several parameters the same argument applies
along every direction. In a pure-state model a single measurement
attains the entire matrix bound precisely
when the mean commutators vanish, i.e., $J_{\im}=0$~\cite{Matsumoto,Ragy2016}.
We call the parameters incompatible when $J_{\im}\ne0$.

\emph{Weighted error and the Holevo bound.}---To compare strategies
when their covariance matrices are unordered, choose a real symmetric
weight $W\ge0$, $W\ne0$. In the eigenbasis of $W$, $\Tr(WC_{\mathcal S})$ is
the sum of the variances of the corresponding parameter combinations,
each multiplied by its eigenvalue. For a diagonal weight these are
the individual parameter variances. Off-diagonal entries allow us,
for example, to give different weights to the sum and difference of
two parameters. The SLD QCRB implies
$\Tr(WC_{\mathcal S})\ge\Tr(WJ^{-1})$. For $W>0$ equality would
require $C_{\mathcal S}=J^{-1}$, which is impossible for incompatible
parameters. For pure states and $W>0$ the HCRB, denoted by
$C_H[W]$, gives the attainable minimum of this weighted error.

The two operator products in the SLD equation enter with the
same coefficient. Giving them different coefficients allows the
mean commutators to enter the precision bound. The
$\beta$-logarithmic derivatives~\cite{MLD,HCRB} satisfy
$\partial_j\rho=\tfrac{1+\beta}{2}\rho L_j^{(\beta)}
+\tfrac{1-\beta}{2}L_j^{(\beta)}\rho$ for $|\beta|<1$.
The associated QFIM has entries
$[J_\beta]_{jk}=\Tr(\partial_j\rho L_k^{(-\beta)})$ and $J_0=J$.
Each $\beta$ gives a quantum Cram\'er--Rao
inequality $C_{\mathcal S}\ge J_\beta^{-1}$ in the Hermitian sense.
For a pure state we obtain
$J_\beta^{-1}=(1-\beta^2)J^{-1/2}(I_n-\beta\tilde J_{\im})^{-1}J^{-1/2}$
(Supplemental Material), with one-sided limits at $\beta=\pm1$.

We write $C$ for a candidate covariance matrix and reserve
$C_{\mathcal S}$ for the covariance attained by a specified
strategy $\mathcal S$.
For example, take two parameters with $J=I_2$ and
$\tilde J_{\im}=\sigma_2$, the second Pauli matrix. The SLD
bound allows $C=I_2$. At $\beta=1$ we have $J_1^{-1}=I_2+\sigma_2$.
Positivity of $C-J_1^{-1}$ now requires
$(C_{11}-1)(C_{22}-1)\ge 1+C_{12}^2$.
The diagonal lower bounds are unchanged, yet the two variances can
no longer both equal one. This additional restriction comes entirely
from the imaginary off-diagonal entries.

For a pure state and $W>0$, the spectral and intrinsic
formulations of Ref.~\cite{HCRB} give
\begin{equation}\label{eq:dual}
 C_H[W]=\max_Y C_Y[W]=\min_{C\in\mathcal C}\Tr(WC).
\end{equation}
Here $Y$ is real antisymmetric with $-I_n\le iY\le I_n$.
Let $P_\beta$ project onto the eigenspace of $iY$ at $\beta$.
Then $C_Y[W]=\sum_\beta\Tr(P_\beta\sqrt W J_\beta^{-1}\sqrt W)$,
where the sum runs over the distinct eigenvalues in $\sigma(iY)$.
In the minimization, $C$ ranges over the real symmetric matrices
satisfying $C\ge J_\beta^{-1}$ for every $-1\le\beta\le1$.
The minimizing matrix gives the variances and correlations that
attain the bound. We say that $W$ selects $C$ when $C$ minimizes
$\Tr(WC)$ over $\mathcal C$. Unless stated otherwise, we take $W>0$.

\emph{The spectral maximization.}---The number of independent
entries of $Y$ is $n(n-1)/2$, irrespective of the dimension of
the probe. For two parameters the eigenvectors of $iY$ can be
fixed in advance. For three parameters and $Y\ne0$, write
$Y\bm x=\beta\,\bm n\times\bm x$ with $\|\bm n\|=1$ and
$0<\beta\le1$. The eigenvalues of $iY$ are $0,\pm\beta$.
Since $P_0=\bm n\bm n^{\mt}$, the SLD term in the sum is the
variance bound for the combination $\bm n^{\mt}\sqrt W\bm\theta$.
Changing the axis changes this combination.

The equations determining the optimal axis and magnitude for
a given $W$ are derived in the Supplemental Material.
Even a change of weight that leaves
the optimal covariance unchanged can rotate the maximizing axis
(Sec.~\ref{sec:examples}). We therefore turn to the minimization over $C$. In the space of real symmetric matrices,
the feasible region is the intersection
$\mathcal C=\bigcap_{|\beta|\le1}\{C:C\ge J_\beta^{-1}\}$.
The state and its derivatives determine every constraint, so
$\mathcal C$ is independent of $W$. As we vary $W$, only the
linear objective $\Tr(WC)$ changes. We can thus study one region
for all weights and use the symmetries of a given weight to
simplify the search for its optimal covariance.

\section{Active constraints and the HCRB}\label{sec:active}

\emph{The boundary of the covariance region.}---A covariance
$C_\star$ attaining the HCRB for $W>0$ lies on the boundary of
$\mathcal C$. At an interior point we could subtract a small
positive multiple of the identity and lower the weighted error.
Thus $\Tr(WC)=C_H[W]$ supports $\mathcal C$ at $C_\star$.

Call $\beta$ active at a feasible $C$ if $C-J_\beta^{-1}$ is
singular. This means that equality holds along at least one
nonzero vector $u$, i.e., $u^\dagger(C-J_\beta^{-1})u=0$.
Such a value exists exactly on the boundary, since the smallest
eigenvalue varies continuously on the compact interval $[-1,1]$.
As $C$ is real and $J_{-\beta}^{-1}=\overline{J_\beta^{-1}}$,
opposite signs count separately for eigenspaces but only once
for constraints.

Does the spectral sum account for every active value?

\begin{theorem}\label{thm:active}
For an $n$-parameter pure-state model, let $C_\star$ attain the HCRB
for $W>0$ and let $Y_\star$ maximize $C_Y[W]$.
The spectrum of $iY_\star$ is exactly the set of active values at
$C_\star$,
\begin{equation}
 \sigma(iY_\star)=
 \{\beta\in[-1,1]:\det(C_\star-J_\beta^{-1})=0\}.
\end{equation}
For each eigenvalue $\beta_\star$ with spectral projector
$P_{\beta_\star}$, we have
\begin{equation}\label{eq:rank}
 \ker(C_\star-J_{\beta_\star}^{-1})
 =\sqrt W\,\ran P_{\beta_\star}.
\end{equation}
The multiplicities of $+1$
and $-1$ in $iY_\star$ equal their respective multiplicities in
$\tilde J_{\im}$.
\end{theorem}

For feasible $C$ and $Y$, the difference $\Tr(WC)-C_Y[W]$
is a sum of nonnegative terms
$\Tr[P_\beta\sqrt W(C-J_\beta^{-1})\sqrt W]$.
Equality requires $(C-J_\beta^{-1})\sqrt W P_\beta=0$ for every
eigenvalue of $iY$. At the optimum, applying the invertible
matrix $\sqrt W$ to an eigenbasis therefore gives $n$ independent
null vectors in total.

Could there be other active values or additional null vectors?
We can count both by counting zeros of the determinant. For a
fixed $C$, the determinant $\det(C-J_\beta^{-1})$ is even in
$\beta$. Multiplying by $\det(I_n-\beta\tilde J_{\im})$ clears
its denominators. With $t=\beta^2$, define
$p_C(t)=\det J\,\det(C-J_\beta^{-1})\allowbreak
\prod_j(1-\alpha_j^2t)$, with one factor per eigenvalue pair.
The factor $\det J$ normalizes the leading coefficient to one.
Indeed, $p_C$ is the determinant of
$\beta^2 I_n-\beta\sqrt J C\sqrt J\,\tilde J_{\im}
+\sqrt J C\sqrt J-I_n$, whose highest power comes from
$\beta^2 I_n$ alone.
Thus $p_C$ has degree $n$ in $t$ and $2n$ in $\beta$.

At an interior active value, positivity on both sides forces
the compression of $C_\star-J_\beta^{-1}$ to the kernel at contact
to vanish to at least second order. A kernel of dimension $s$
therefore gives a zero of order at least $2s$ in $\beta$
(Supplemental Material). At either endpoint the determinant
vanishes to order at least $s$. The product adds another
$r$, where $r$ is the multiplicity of that endpoint in
$\tilde J_{\im}$. Since $C_\star$ is invertible and
$\operatorname{rank}J_{\pm1}^{-1}=r$, we have $s\le r$.
The $n$ known vectors thus exhaust the degree $2n$. There is
no room for further contacts or null directions, and $s=r$
at each endpoint. In particular,
$p_{C_\star}(\beta^2)=[\det(\beta I_n-iY_\star)]^2$.

\emph{The MLD bound.}---Let $C_\beta[W]$ be the minimum of
$\Tr(WC)$ over real symmetric $C\ge J_\beta^{-1}$. The MLD bound
$C_{\rm MLD}[W]=\max_{0\le\beta\le1}C_\beta[W]$~\cite{MLD}
uses the strongest single constraint. The HCRB imposes all of them simultaneously.

By Theorem~\ref{thm:active}, a finite selection of constraints
gives the HCRB exactly when it includes every active magnitude
$|\beta|$. Including them all suffices by the spectral sum. If one
is omitted, the remaining kernels and their conjugates span a
proper subspace. Choose a real unit vector $u$ orthogonal to it.
On the orthogonal complement of its kernel each retained matrix
$C_\star-J_\beta^{-1}$ is strictly positive. Since the list is
finite, a common $\epsilon>0$ exists for which
$C_\star-\epsilon uu^{\mt}$ satisfies all retained constraints
and has smaller weighted error.

It follows that the MLD bound equals the HCRB precisely when all
eigenvalues of $iY_\star$ have the same magnitude. This recovers
the two-parameter result~\cite{Hamada}. For odd $n$ one eigenvalue
is zero. If all were zero, Theorem~\ref{thm:active} would give
$C_\star=J^{-1}$, which is infeasible for incompatible parameters.
Thus for odd $n$ and incompatible parameters the MLD bound is
strictly below the HCRB. For three incompatible parameters the two indispensable
constraints are the SLD bound and one pair $\pm\beta_\star$ with
$\beta_\star>0$.

How much can be lost by retaining just one constraint? In the
vacuum example of Sec.~\ref{sec:examples}, the strongest single
bound occurs at $\beta=1/2$. Comparing the pair $\pm1/2$ with
every $\beta$ gives a guarantee for all models,
\begin{equation}\label{eq:mld}
 \tfrac34 C_H[W]\le C_{1/2}[W]\le C_{\rm MLD}[W]\le C_H[W].
\end{equation}
Indeed, the pure-state formula for $J_\beta^{-1}$ gives
$\tfrac{1+\beta}{2}J_{1/2}^{-1}
+\tfrac{1-\beta}{2}J_{-1/2}^{-1}\ge\tfrac34 J_\beta^{-1}$.
A real $C\ge J_{1/2}^{-1}$ also dominates $J_{-1/2}^{-1}$,
so $4C/3$ satisfies every constraint. Minimizing over $C$ gives
the first inequality. The factor $3/4$ is sharp for each $n\ge3$.
The same bound holds for mixed states under the assumptions of
the spectral formula in Ref.~\cite{HCRB}, without requiring
single-copy attainability (Supplemental Material).

\section{Weights selecting the same covariance}\label{sec:weights}

For a given $W>0$, Theorem~\ref{thm:active} fixes the action of
$C_\star$ on a basis. Summing over the eigenspaces gives the unique
optimum $C_\star(W)=\sum_\beta J_\beta^{-1}\sqrt W P_\beta W^{-1/2}$.
Which other weights select this same covariance? These are precisely
the weights for which we can keep both the measurement and the
estimates assigned to its outcomes.

For $C\in\mathcal C$, write $\mathcal E_\beta=\ker(C-J_\beta^{-1})$
and $m_\beta=\dim_{\cf}\mathcal E_\beta$. The sums below run over
the signed active values. We take $m_0=0$ when zero is inactive.
By Eq.~\eqref{eq:rank}, applying $W^{-1/2}$ to these kernels at
the optimum recovers mutually orthogonal eigenspaces. This
explains why the inverse weight enters the following test.
The direct sum itself need not be orthogonal in the usual inner product.

\begin{theorem}\label{thm:weights}
For an $n$-parameter pure-state model, a feasible $C$ is optimal
for some positive-definite weight if and only if $ \cf^n=\bigoplus_\beta\mathcal E_\beta $.
In that case, $W>0$ selects $C$ if and only if the summands are
mutually orthogonal in the $W^{-1}$ inner product,
\begin{equation}\label{eq:weight-orthogonality}
 u^\dagger W^{-1}v=0
 \quad (u\in\mathcal E_\beta,\ v\in\mathcal E_\gamma,\ \beta\ne\gamma).
\end{equation}
If $C=C_\star(W)$ and $Y_\star$ maximizes $C_Y[W]$, the equivalent
test for a second weight $W'>0$ is
\begin{equation}\label{eq:weight-commutator}
 C_\star(W')=C_\star(W)
 \ \Longleftrightarrow\ [Y_\star,W^{-1/2}W'W^{-1/2}]=0 .
\end{equation}
The family of positive-definite weights selecting $C$ has real
dimension $ d_W=m_0(m_0+1)/2+\sum_{\beta>0}m_\beta^2
 \ge \left\lceil n/2\right\rceil $.
Equality holds precisely when $iY_\star$ has simple spectrum.
\end{theorem}

To see how the dimension arises, choose a basis matrix $U_\beta$
for each kernel, with $U_{-\beta}=\overline{U_\beta}$.
When the direct sum holds, the orthogonality condition gives
a block decomposition $W=\sum_\beta U_\beta H_\beta U_\beta^\dagger$
with $H_\beta>0$ and $H_{-\beta}=\overline{H_\beta}$.
Each block supports $C$ because every feasible $B$ satisfies
$U_\beta^\dagger(B-C)U_\beta\ge0$. The zero block is real
symmetric. Each nonzero pair contributes one independent
Hermitian block with $m_\beta^2$ independent real parameters (Supplemental Material).

\emph{Testing a new weight.}---Given a feasible $C$, first check
that its active kernels form the direct sum in
Eq.~\eqref{eq:active-sum}. Only then does
Eq.~\eqref{eq:weight-orthogonality} test whether a weight selects it.
If $C=C_\star(W)$ is already known, the direct sum is automatic.
Equation~\eqref{eq:weight-commutator} asks whether
$W^{-1/2}W'W^{-1/2}$ preserves every eigenspace of $iY_\star$,
so we need not maximize again for $W'$.
At fixed $C_\star$ the eigenvalues of $iY_\star$ and their
multiplicities stay fixed, but its eigenspaces
$W^{-1/2}\mathcal E_\beta$ can rotate as the weight changes.
We will see such a rotation in single-photon polarimetry.

\emph{Reassigning estimates.}---Could a measurement remain optimal
for more weights if we changed the estimates after recording the
outcomes? For a strategy optimal at $W>0$, any other locally
unbiased assignment to the same outcomes adds a positive
semidefinite matrix to its covariance (Supplemental Material).
It can therefore never lower the weighted error for any new
positive-definite weight. If $C_\star(W')\ne C_\star(W)$,
attaining the new optimum requires changing the measurement.

\emph{Why three parameters?}---For two incompatible parameters,
the single pair $\pm\beta_\star$ fixes the weight up to scale.
Multiplying $W$ by a positive scalar leaves the optimum unchanged,
so fixing $\Tr W=1$ removes exactly one degree of freedom.
For $n\ge3$ at least $\lceil n/2\rceil-1$ remain, where
$\lceil x\rceil$ is the smallest integer greater than or equal to $x$.
Three is therefore the smallest number of parameters for which
every optimal strategy is guaranteed to remain optimal for
nonproportional weights.

For three incompatible parameters the eigenvalues $0,\pm\beta_\star$
are simple. The zero eigenvalue supplies one real coefficient
and the conjugate pair shares a second. Hence $d_W=1+1=2$,
and fixing the trace leaves $\lceil3/2\rceil-1=2-1=1$ free
parameter. We may vary the ratio of the two coefficients
without changing the optimal strategy. If $u$ is a real vector spanning
$\mathcal E_0$, the variance of $u^{\mt}\hat{\bm\theta}$ is
$u^{\mt}J^{-1}u$. Up to scale, we may change only the cost assigned
to this variance. The next section gives its full allowed range.

\emph{The weight $W=J$.}---For any number of parameters,
Eq.~\eqref{eq:weight-orthogonality} singles out $C_\star(J)$.
Among the covariances optimal for positive-definite weights, it
is the unique one for which the spaces $J^{-1/2}\mathcal E_\beta$
are mutually orthogonal in the ordinary inner product. These are
the active kernels in coordinates where the SLD bound is the identity.

\section{The three-parameter ridge}\label{sec:ridge}

We now use these coordinates to solve the three-parameter problem.
After normalizing the SLD bound we can still rotate or reflect
the axes. Choose an orthogonal $R$ such that
$R^{\mt}\tilde J_{\im}R=\alpha\sigma_2\oplus0$, with $\sigma_2$
the second Pauli matrix. The magnitude $|\alpha|\le1$ is the
largest eigenvalue of $\tilde J_{\im}$. For incompatible parameters
we orient the first two axes so that $\alpha>0$.
They span the incompatible plane. In the compatible case
$\alpha=0$, all positive-definite weights select $C_\star=J^{-1}$.

Write $D=R^{\mt}\sqrt J C\sqrt J R$ and
$K_\beta=R^{\mt}\sqrt J J_\beta^{-1}\sqrt J R$. The transformed
region $\mathcal D$ consists of the real symmetric $D$ satisfying
$D\ge K_\beta$ for all $|\beta|\le1$. The corresponding weight
$\widetilde W=R^{\mt}J^{-1/2}WJ^{-1/2}R$ gives
$\Tr(\widetilde W D)=\Tr(WC)$. In these coordinates $K_0=I_3$ and
$K_\beta=(q_\beta I_2+p_\beta\sigma_2)\oplus(1-\beta^2)$,
where $q_\beta=(1-\beta^2)/(1-\alpha^2\beta^2)$ and
$p_\beta=\alpha\beta q_\beta$, with limits at $\beta=\pm1$.
In particular, $K_{\pm1}=0$ for $|\alpha|<1$ and
$K_{\pm1}=(I_2\pm\alpha\sigma_2)\oplus0$ for $|\alpha|=1$.
We write $D_\star$ for the transform of $C_\star(W)$ at a
specified $W>0$.

Denote by $\partial\mathcal D_0$ and $\partial\bar{\mathcal D}$
the parts of the boundary where the SLD constraint and a pair
$\pm\beta_*$ with $\beta_*>0$ are active, respectively.
For $0<\alpha\le1$, the union of the minimizers of
$\Tr(\widetilde W D)$ as $W$ ranges over each class is
\begin{equation}\label{eq:boundary-ridge}
\begin{cases}
 \partial\mathcal D=\partial\mathcal D_0\cup\partial\bar{\mathcal D},
   & W\ge0,\ W\ne0,\\
 \mathrm{ridge}=\partial\mathcal D_0\cap\partial\bar{\mathcal D},
   & W>0 .
\end{cases}
\end{equation}
We define the normal cone at $D$ as the real symmetric matrices
$N$ satisfying $\Tr[N(D'-D)]\ge0$ for every $D'\in\mathcal D$.
The sign points toward increasing error. Each such $N$ is
positive semidefinite because $D+X$ is feasible for any $X\ge0$.
For any nonzero $u\in\ker(D-K_\beta)$, the matrix
$\re(uu^\dagger)$ is one such normal since
$u^\dagger(D'-D)u=u^\dagger(D'-K_\beta)u\ge0$.
Theorem~\ref{thm:active} requires
both contacts for $W>0$. Conversely, the kernels at $0,\pm\beta_*$ at
their intersection span $\cf^3$ (Supplemental Material), so
Theorem~\ref{thm:weights} gives a positive-definite supporting weight.
For $0<\alpha<1$, the matrix $\diag{1,(1-\alpha^2)^{-1},1}$
is minimal in the Loewner order, meaning that no distinct
feasible matrix lies below it. It lies outside the ridge since
only the SLD constraint is active.
The Supplemental Material parametrizes both parts of the boundary.

A singular weight assigns a cost to at most two
parameter combinations, possibly in the presence of nuisance
parameters~\cite{Suzuki2020}. We focus henceforth on $W>0$.
Let $D_i$ denote an arbitrary ridge point. Then
$\det(D_i-I_3)=0$ and $\det(D_i-K_{\beta_*})=0$.
The first equality gives a real direction along which the
estimate attains its SLD bound. The real and imaginary parts
of a vector spanning $\ker(D_i-K_{\beta_*})$ supply the other
two independent directions. For any positive-definite weight
selecting $D_i$, Theorem~\ref{thm:active} identifies $\beta_*$
with the positive eigenvalue $\beta_\star$ of $iY_\star$.

The polynomial of Sec.~\ref{sec:active} combines these two
equalities. Since $\det(D-K_\beta)=\det J\,\det(C-J_\beta^{-1})$,
the same polynomial in the normalized coordinates is the monic
cubic $p_D(t)=(1-\alpha^2t)\det(D-K_\beta)$, with $t=\beta^2$.
The SLD contact gives $p_{D_i}(0)=0$. For $0<\alpha<1$, the
nonzero contact gives a root $t_*=\beta_*^2$ strictly between
zero and one. Nonnegativity on $[0,1]$ forces this root to be
double, so $p_{D_i}(t)=t(t-t_*)^2$. For $\alpha=1$ the determinant
itself is a strictly concave quadratic in $t$ with leading
coefficient $-1$. It cannot vanish in the interior, so $t_*=1$.
The determinant is then $t(1-t)$, and the prefactor $1-t$
supplies the second zero at unity.

Writing $U(\phi)$ for a planar rotation through $\phi$ and
$Q=U(\phi)\oplus1$, we obtain the following parametrization.

\begin{theorem}\label{thm:ridge}
For $0<|\alpha|\le1$, a covariance is optimal for some
positive-definite weight if and only if it has the form
$C_\star=J^{-1/2}RD_i R^{\mt}J^{-1/2}$, where
\begin{equation}\label{eq:matrix}
 D_i=Q\begin{pmatrix}
 1+l+\kappa^2&\kappa\sqrt h&\sqrt{(c-1)l}\\
 \kappa\sqrt h&1+h&0\\
 \sqrt{(c-1)l}&0&c
 \end{pmatrix}Q^{\mt}.
\end{equation}
Here $c\ge1$, $l>0$, $\kappa\in\rf$ and $0\le\phi<2\pi$.
Retain the triples $(c,l,\kappa)$ for which
\[
 \begin{aligned}
 \alpha^2l(1-t_*)^2
 &=(1-\alpha^2)\big[(l+c-1+t_*)^2\\
 &\phantom{=(1-\alpha^2)\big[}{}+l\{1+\alpha^2(c-1)\}\kappa^2\big]
 \end{aligned}
\]
has a solution $0<t_*\le1$. This solution is unique and gives
\[
 h=\frac{(c-1+t_*)^2+(1-\alpha^2)(c-1)l}
         {[1+\alpha^2(c-1)]l}.
\]
For $|\alpha|=1$ these expressions give $t_*=1$ and $h=c/l$.
For a specified $W>0$, the HCRB is
$C_H[W]=\min_{c,l,\kappa,\phi}\Tr(\widetilde W D_i)$.
\end{theorem}

To see how the four parameters arise, write $A$ for the planar
block of $D_i$, $\ket v$ for the first two entries of its last
column and $c$ for its last diagonal entry. On the ridge
$A-I_2>0$. The SLD saturation condition therefore reads
$c-1=\bra v(A-I_2)^{-1}\ket v$. Choose the first planar axis along
$\ket v$ when it is nonzero. In this frame put $h=A_{22}-1$,
$\kappa=A_{12}/\sqrt h$ and $l=A_{11}-1-\kappa^2$.
Then $\braket vv=(c-1)l$, which gives the matrix in Theorem~\ref{thm:ridge}
upon rotating back. Matching the two remaining coefficients of
the cubic gives the equations for $t_*$ and $h$. For $0<\alpha<1$
the left side of the first equation decreases and the right side
increases on $[0,1]$. A solution exists precisely when the left side is larger at
$t_*=0$. Conversely, the cubic identity together with
$D_i\ge I_3$ ensures feasibility. For $\beta\ne0$ the planar
Schur complement of the last entry of $D_i-K_\beta$ has positive
trace and nonnegative determinant (Supplemental Material).

\emph{Weights selecting a given covariance.}---Fix $D_i$ and
choose unit vectors $u_0$ and $u_*$ in $\ker(D_i-I_3)$ and
$\ker(D_i-K_{\beta_*})$, respectively, with $u_0$ real and
$\beta_*=\sqrt{t_*}$. Either null vector gives a supporting normal,
but neither normal alone has rank three. The full set of
positive-definite weights selecting $D_i$ is
\begin{equation}\label{eq:cone}
 \widetilde W=\mu\,\re(u_*u_*^\dagger)+\nu\,u_0u_0^{\mt},
 \qquad \mu,\nu>0 .
\end{equation}
To apply Theorem~\ref{thm:weights} here, note that
$\ker(D-K_\beta)=R^{\mt}J^{-1/2}\mathcal E_\beta$.
The three lines spanned by $u_0,u_*,\overline{u_*}$ must therefore
be mutually orthogonal in the $\widetilde W^{-1}$ inner product.
The two conjugate lines have equal coefficients in a real weight,
giving the stated decomposition.

The nonzero pair gives a rank-two normal
and the SLD contact gives a rank-one normal.
Allowing $\mu,\nu\ge0$ gives the entire two-dimensional normal
cone at $D_i$. Its relative interior consists of precisely the
positive-definite weights selecting $D_i$. On either bounding
ray the weight is singular, and the same measurement and
estimates still attain the minimum.

In the original coordinates, fix one such weight $W$ and take
a nonzero real $u\in\ker(C_\star-J^{-1})$. Up to an overall
factor the entire family is $W(\tau)=W+\tau uu^{\mt}$ with
$\tau>-1/(u^{\mt}W^{-1}u)$, so only the weight on the variance
of $u^{\mt}\hat{\bm\theta}$ changes (Supplemental Material).

\emph{Symmetries of the optimal covariance.}---For a planar rotation
or reflection $O$, let $Q_O=O\oplus1$. The relation
$Q_OK_\beta Q_O^{\mt}=K_{(\det O)\beta}$ ensures that the covariance
region is invariant. For $0<|\alpha|\le1$,
\begin{equation}\label{eq:sym}
 Q_O\widetilde WQ_O^{\mt}=\widetilde W
 \quad\Longleftrightarrow\quad
 Q_OD_\star Q_O^{\mt}=D_\star .
\end{equation}
Uniqueness gives the forward implication. The converse follows
because a symmetry of $D_\star$ preserves $u_0$ up to sign and
maps $u_*$ to itself or its complex conjugate up to a phase.
It therefore preserves each generator of the normal cone separately
and hence every weight selecting $D_\star$.

Symmetry simplifies both optimizations. To compare the spectral
problems, write $R^{\mt}J^{-1/2}\sqrt W=\sqrt{\widetilde W}\,O_W$
with $O_W$ orthogonal. In the normalized coordinates the maximizer
is $O_WY_\star O_W^{\mt}$, which we denote here by $Y_\star$.
The eigenspaces of $iY_\star$ are now
$\widetilde W^{-1/2}\ker(D_\star-K_\beta)$.
A symmetry of $\widetilde W$ therefore gives
$Q_O(iY_\star)Q_O^{\mt}=(\det O)iY_\star$,
since a reflection exchanges the two nonzero eigenspaces.
For highly symmetric weights,
this equivalence fixes the block structure of $D_\star$ directly
and can reduce the problem to a single variance.

The axis can also have more symmetry than the weight. For every
diagonal weight a rotation through $\pi$ fixes the weight and
forces the axis along the third direction. At $\alpha=1$, $I_3$
and $\diag{4,1,1}$ even give the same $Y_\star$, since
$\beta_\star=1$. Their optimal covariances are $\diag{2,2,1}$
and $\diag{3/2,3,1}$, respectively.

Write $A_W,\ket w,c_W$ for the blocks of $\widetilde W$
corresponding to $A,\ket v,c$. Taking $O=-I_2$ in the symmetry relation
and using Theorem~\ref{thm:ridge} gives
$\ket w=0\Leftrightarrow\ket v=0\Leftrightarrow c=1$.
Thus the third parameter, though compatible with the other two,
attains its SLD bound precisely when the weight leaves it
uncoupled. By the block structure of $K_\beta$, the minimum
weighted error for $\ket v=0$ is $C_H^{(2)}[A_W]+c_W$,
where $C_H^{(2)}$ denotes the HCRB for the first two normalized
parameters with the third fixed. Hence
$C_H[W]<C_H^{(2)}[A_W]+c_W$ for $\ket w\ne0$,
with equality for $\ket w=0$.

The planar symmetries further distinguish four cases.

For $\ket w=0$ and $A_W=\lambda I_2$, all planar rotations
preserve the weight, so $A=dI_2$.
The smallest allowed $d$ is the maximum of $q_\beta+|p_\beta|$,
giving $d=2/(1+\sqrt{1-\alpha^2})$ at $\beta_\star=\alpha d/2$.
In particular $C_H[W]=2\lambda d+c_W$.

For $\ket w=0$ and unequal planar eigenvalues $\lambda_1,\lambda_2$,
reflections about the principal axes make $A$ diagonal in the
same basis as $A_W$. For a fixed $\beta\ge0$, the two excess
variances $A_{jj}-q_\beta$ have product at least $p_\beta^2$.
At minimum cost their weighted contributions are equal.
Maximizing $q_\beta\Tr A_W+2p_\beta\sqrt{\det A_W}$ over
$0\le\beta\le1$ gives $\beta_\star$. The two planar variances
are $q_{\beta_\star}+p_{\beta_\star}\sqrt{\lambda_k/\lambda_j}$
for $j\ne k$.

If $\ket w\ne0$ is an eigenvector of $A_W$, reflection about
its span fixes $\ket v$ along the same line and makes $A$ diagonal
in the principal basis. The term $2\braket wv$ in the weighted
error selects the antiparallel orientation. Thus $\kappa=0$
and only $c,l$ remain to be optimized. The same reflection
confines the maximizing axis to the plane of $\ket w$ and
the third axis. Its tilt can vary even at fixed $D_\star$
(Sec.~\ref{sec:examples}).

For all other couplings there is no planar symmetry. The converse symmetry relation
excludes both $\ket v=0$ and $A\ket v$
parallel to $\ket v$. In this case $c>1$ and $\kappa\ne0$,
and all four parameters enter the minimization.

\section{Single-copy estimation}\label{sec:single}

The preceding analysis identifies the covariance to be attained
and all the weights for which it is optimal. We next construct one
measurement and one assignment of estimates for this entire family.
The construction uses the canonical observables and their weakly
commuting completion in Eqs.~(7) and (9) of Ref.~\cite{HCRB}.

\begin{corollary}
For every covariance in Theorem~\ref{thm:ridge} a single-copy measurement with
four outcomes and a locally unbiased estimator attain $C_\star$
simultaneously for all positive-definite weights in its normal cone.
Four is the minimum number of outcomes.
\end{corollary}

At the estimation point write $\ket\psi=\ket{\psi_{\bm\theta_0}}$
and $\ket{d_j}=(I-\rho)\ket{\partial_j\psi}$. The projection
removes the derivative of the unobservable phase. We seek
Hermitian operators $X_j$ for the centered estimates, on an
enlarged space if necessary. Only their actions
$\ket{x_j}=X_j\ket\psi$ enter the construction~\cite{Matsumoto,HCRB}.
Local unbiasedness requires $\braket{\psi}{x_j}=0$ and
$2\re\braket{d_k}{x_j}=\delta_{kj}$. We also impose
$\braket{x_j}{x_k}=(C_\star)_{jk}$. This real Gram matrix gives
weak commutativity, $\bra\psi[X_j,X_k]\ket\psi=0$, and enables
us to realize the desired covariance by a projective measurement.

Return to the original parameters and choose any $W>0$ selecting
$C_\star$. By Theorem~\ref{thm:active}, $P_\beta$ projects
orthogonally onto $W^{-1/2}\ker(C_\star-J_\beta^{-1})$.
These spaces are lines for incompatible parameters. In the
compatible case there is only $P_0=I_3$. No further maximization
is needed. Let the columns $\bm d$ and $\bm x^0$ have entries
$\ket{d_j}$ and $\ket{x_j^0}=X_j^0\ket\psi$, where $X_j^0$ are the
canonical observables. For $|\alpha|<1$ we obtain
$\bm x^0=2\sum_{\beta\in\sigma(iY_\star)}
W^{-1/2}P_\beta\sqrt W C_\star\bm d/(1-\beta)$.
Indeed, $L_j^{(\beta)}\ket\psi=2\ket{d_j}/(1-\beta)$ and
Theorem~\ref{thm:active} implies
$P_\beta\sqrt W J_\beta^{-1}=P_\beta\sqrt W C_\star$.
In this case the three kets already have the required Gram matrix,
so we take $X_j=X_j^0$.

For $|\alpha|=1$ we sum the three contributions at $\beta=0,\pm1$
and obtain
$\bm x^0=2\sum_{\beta=0,\pm1}W^{-1/2}P_\beta\sqrt W
\allowbreak\,J^{-1/2}R\allowbreak{}\times\diag{1,1,1+\beta}R^{\mt}J^{-1/2}\bm d$.
At each endpoint we hold the spectral projector fixed and take
the one-sided limit of the product
$J_\beta^{-1}\bm L^{(\beta)}\ket\psi$ as in Eq.~(7) of Ref.~\cite{HCRB}.
Here $\bm L^{(\beta)}$ is the column of logarithmic derivatives,
which can individually diverge.
The first two entries of $R^{\mt}J^{-1/2}\bm d$ are proportional,
so the three canonical kets span at most two dimensions, whereas
$C_\star$ has rank three. For the Gram matrix
$\Delta^0_{jk}=\braket{x_j^0}{x_k^0}$, we show in the Supplemental
Material that $C_\star-\Delta^0$ is positive semidefinite of rank
one. Hence $C_\star-\Delta^0=zz^\dagger$, where $z\in\cf^3$ is
a unit eigenvector scaled by the square root of the sole positive
eigenvalue.

In this case choose a unit vector $\ket a$ orthogonal to the state and all
its derivatives, adding one dimension if necessary. The completion
of Ref.~\cite{HCRB} takes the form
$X_j=X_j^0+z_j^*\ketbra{a}{\psi}+z_j\ketbra{\psi}{a}$.
Consequently $\ket{x_j}=X_j\ket\psi=\ket{x_j^0}+z_j^*\ket a$.
This adds precisely $z_jz_k^*$ to the Gram matrix element
$\Delta^0_{jk}$ while leaving the means and their derivatives
unchanged.

To implement the estimation, set $\ket{e_0}=\ket\psi$ and
$\ket{e_j}=\sum_k(C_\star^{-1/2})_{jk}\ket{x_k}$ for $j=1,2,3$.
These four vectors are orthonormal. Following Ref.~\cite{HCRB},
choose a real orthogonal change of basis for which every measurement
vector overlaps the state. One choice is
$\ket{h_0}=\tfrac12\sum_{\ell=0}^3\ket{e_\ell}$ and
$\ket{h_r}=(\sum_{\ell=0}^{r-1}\ket{e_\ell}-r\ket{e_r})/
\sqrt{r(r+1)}$ for $r=1,2,3$.
Measure the four projectors $\Pi_r=\ketbra{h_r}{h_r}$, including
any complementary projection in $\Pi_0$. On observing $r$, report
$\hat\theta_{j|r}=\theta_{0,j}+
\braket{h_r}{x_j}/\braket{h_r}{\psi}$.
The ratio is real since $C_\star^{1/2}$ and the change of basis
are real. At $\bm\theta_0$ the four probabilities are
$1/4,1/2,1/6,1/12$, respectively.

In fact, $\sum_r(\hat\theta_{j|r}-\theta_{0,j})\Pi_r\ket\psi
=\ket{x_j}$. Taking its overlap with the state and with the state
derivatives gives local unbiasedness. Taking inner products of
these identities gives the covariance $C_\star$, since the
projectors are orthogonal. If an extra dimension was used,
compressing the projectors to the original space preserves all
outcome probabilities and hence the first and second moments of
the estimates.

Four outcomes are necessary because $m$ outcomes give a covariance
of rank at most $m-1$. For four outcomes the probability vector and
its three derivatives form a basis by normalization and local
unbiasedness, so the estimates are unique and no reassignment can
attain the HCRB for a positive-definite weight outside this normal cone.

\section{Examples}\label{sec:examples}

\begin{figure*}[t]
\centering
\includegraphics[width=\textwidth]{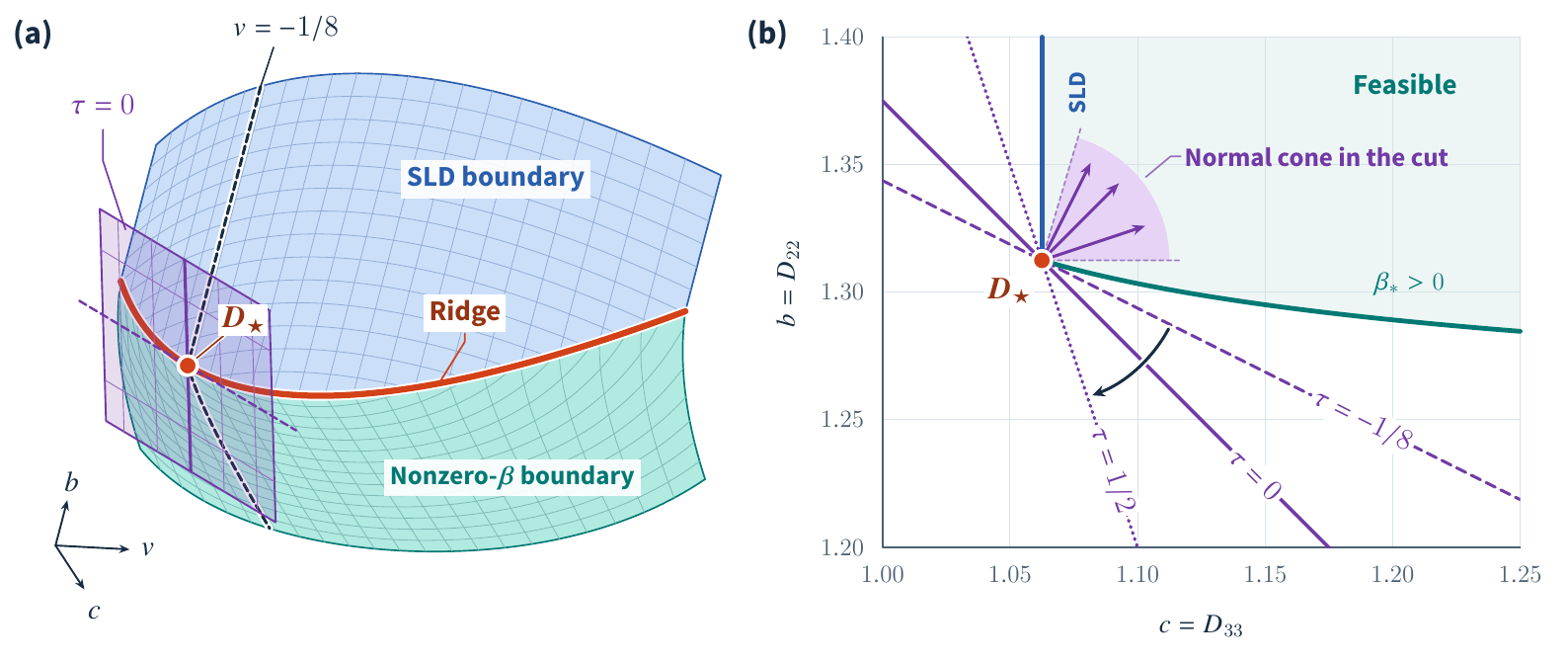}
\caption{Covariance boundary and supporting weights for the single-photon model.
(a) At $\alpha=4/5$ we fix $D_{11}=5/4$, $D_{12}=D_{23}=0$ and vary
$(v,c,b)=(D_{13},D_{33},D_{22})$. The SLD boundary (blue) and the
boundary with a nonzero active pair (green) meet along the ridge
(orange). The supporting plane is shown at $\tau=0$.
(b) In the cut $v=-1/8$, the supporting lines for $\tau=-1/8,0,1/2$
pass through the same optimum $(c,b)=(17/16,21/16)$. The arrows
indicate their inward normals and the shaded sector is the normal
cone in this cut.}
\label{fig:ridge}
\end{figure*}

\emph{Path and polarization.}---Optical rotation and linear
birefringence often occur together in polarimetry~\cite{Champion1972}.
Hou~\textit{et~al.}~\cite{Hou2021} used the path of a single photon
as an ancilla to estimate a polarization transformation common to
both paths. Consider instead a sample for which both paths undergo
the same optical rotation but only path~0 exhibits linear
birefringence. We use this example to determine exactly how the
relative importance of the rotation and birefringence errors can
change while a fixed four-outcome measurement remains optimal.

With $P_0^{\mathrm{path}}=\ketbra00$ acting on path and the Pauli matrices acting
on polarization, the evolution is $U=e^{-iH}$ with
$H=P_0^{\mathrm{path}}\otimes(p\sigma_x+q\sigma_y)+\phi I\otimes\sigma_z$.
In the circular polarization basis
$(p,q)=(\delta/2)(\cos2\vartheta,\sin2\vartheta)$ describes a
retardance $\delta$ with axes oriented at
$\vartheta$~\cite{Jones1948,DiColandrea}. At zero retardance the
axes are undefined, while $p$ and $q$ remain regular coordinates.
Path~1 provides a reference for separating the common rotation
$\phi$ from the transformation on path~0.

We restrict the input to a pure state of path and polarization,
with no other ancilla during the encoding.
At the origin the three mean generator commutators are proportional
to the components of the unnormalized polarization Bloch vector in
path~0. For a pure input the conditional polarization in this path
is pure whenever the path is occupied. All three components can
therefore vanish only if path~0 is empty, in which case the probe
carries no information about $p$ or $q$. In fact the SLD QCRB is
unattainable at every point with $J>0$ (Supplemental Material).

Prepare $(4\ket0+3\ket1)\ket{+x}/5$, where $\ket{+x}$ is the
eigenstate of $\sigma_x$ with eigenvalue $+1$. At the origin
$J=4\diag{144/625,16/25,1}$ in the order $(p,q,\phi)$ and
$\alpha=4/5$. We order the normalized coordinates as $(\phi,q,p)$.
The incompatible plane is then spanned by $\phi$ and $q$.
Choose a weight coupling the rotation to the first component
of birefringence. The weight and resulting covariance are
\[
 \widetilde W=\begin{pmatrix}8/5&0&1\\0&1&0\\1&0&1\end{pmatrix},
 \quad D_\star=\begin{pmatrix}5/4&0&-1/8\\0&21/16&0\\-1/8&0&17/16\end{pmatrix}.
\]
Reflection of $q$ leaves the weight invariant, fixing $\kappa=0$
and the direction of $\ket v$. Minimizing over $l$ and $c$ gives
$l=1/4$, $c=17/16$, $h=5/16$ and $\beta_\star=\sqrt{85}/20$.
The resulting HCRB is $33/8$. Although $J$ is diagonal, the errors
in $p$ and $\phi$ are correlated, with $(C_\star)_{p\phi}=-25/384$.
The negative covariance reduces the weighted error by $1/4$ relative
to the contribution of the three variances alone.

We can also check optimality directly. The two kernels have
unnormalized generators $u_0=(1,0,2)^{\mt}$ and
$u_*=(11,i\sqrt{85},5)^{\mt}$. In terms of these vectors,
$\widetilde W=\tfrac{3}{17}u_0u_0^{\mt}
+\tfrac{1}{85}\re(u_*u_*^\dagger)$.
For $\widetilde W(\tau)=\widetilde W+\tau u_0u_0^{\mt}$ with
$\tau>-3/17$, the supporting plane turns about the tangent to
the ridge at $D_\star$ in the section shown in Fig.~\ref{fig:ridge}.
In physical coordinates the weight is
$W(\tau)=\sqrt J R\widetilde W(\tau)R^{\mt}\sqrt J$.
Up to sign, $\sqrt J R u_0=(48/25,0,2)^{\mt}$ in the order
$(p,q,\phi)$. The variance of $2\hat\phi+(48/25)\hat p$
attains its SLD bound of $\|u_0\|^2=5$, so the same measurement
and estimates give $C_H[W(\tau)]=33/8+5\tau$.

For this family the maximizing axis in normalized coordinates is
parallel to $\widetilde W(\tau)^{-1/2}u_0$. It is tilted at
$\tau=0$ and parallel to the third axis at $\tau=2/17$.
No change to the apparatus is required. The four measurement
vectors span the path and polarization space. A linear optical
network can map them to four distinct output modes for photon
detection~\cite{Reck1994,Englert2001}. The measurement basis and
the estimates for each detector are given in the Supplemental Material.

\emph{Displacement and squeezing.}---Fock states have been used
to sense displacements in trapped ions~\cite{Wolf2019} and microwave
cavities~\cite{Deng2024}. Squeezing of number states has also been
demonstrated~\cite{Cai2026}. Oh~\textit{et~al.}~\cite{Oh2020} studied
joint estimation of displacement and squeezing strengths without a
phase reference. With a fixed reference we can estimate the two
components of the displacement and the signed squeezing amplitude.
Does estimating the squeezing reduce the precision available for
the displacements?

Here $n$ denotes the occupation number of the mode with
annihilation operator $a=(Q+iP)/\sqrt2$ and $[Q,P]=iI$.
We squeeze the number state $\ket n$ and then displace it
in phase space. The output state is
$\ket{\psi_{p,q,s}}=e^{i(pQ-qP)}\allowbreak\,e^{s(a^2-a^{\dagger2})/2}\ket n$. The means of $Q$ and $P$ are $q$ and $p$,
and their variances are $(n+\tfrac12)e^{-2s}$ and
$(n+\tfrac12)e^{2s}$, respectively. At the origin the two
displacement derivatives involve $\ket{n\pm1}$, while the squeezing
derivative involves $\ket{n\pm2}$, with negative photon numbers
omitted. Thus the squeezing direction is orthogonal to the two
displacement directions. In the order $(p,q,s)$ we obtain
$J=\diag{2(2n+1),2(2n+1),2(n^2+n+1)}$ and
$J_{\im}=2\sigma_2\oplus0$. The displacement incompatibility is
therefore $\alpha=1/(2n+1)$, the same as for known
squeezing~\cite{Frigerio2025}.

Take $W=\diag{w,w,w_s}>0$. The normalized weight is rotationally
invariant in the displacement plane. The first case of Sec.~\ref{sec:ridge}
gives $\beta_\star=(\sqrt{n+1}-\sqrt n)^2$ and
$C_\star=\diag{\beta_\star,\beta_\star,1/[2(n^2+n+1)]}$.
The displacement errors are as small as for known squeezing,
while the squeezing error attains its single-parameter SLD bound.
The HCRB is $2w\beta_\star+w_s/[2(n^2+n+1)]$.
For example, the trace-one weights $W=\diag{w,w,1-2w}$ with
$0<w<1/2$ all select this covariance. This is the one free
parameter counted in Sec.~\ref{sec:weights}.
With no trace constraint, doubling $w_s$ preserves optimality,
whereas doubling just one displacement weight takes us outside
the normal cone and requires a different measurement.

For the vacuum with $w_s=2w$, the HCRB is
$3w$~\cite{Bressanini2024}. A single constraint gives
$C_\beta[W]=w(1+\beta)+w(1-\beta^2)$ for $0\le\beta\le1$.
The first term comes from the displacements and the second from
squeezing. Their sum is largest at $\beta=1/2$, although only
$0,\pm1$ are active at $C_\star$. Thus the MLD bound is $9w/4$,
exactly $3/4$ of the HCRB (Supplemental Material).

For the vacuum both displacement derivatives are proportional to
$\ket1$. The squeezing derivative is proportional to $\ket2$.
Choosing $\ket a=\ket3$ in Sec.~\ref{sec:single} gives
$\ket{e_1}=i(\ket1+\ket3)/\sqrt2$,
$\ket{e_2}=(\ket1-\ket3)/\sqrt2$ and $\ket{e_3}=-\ket2$.
The measurement therefore acts within the first four number
states at the estimation point. The extra direction needed for
the two displacement estimates is already available in the mode.

For comparison, consider a two-mode squeezed vacuum of known
strength $r>0$. The signal mode $a$ undergoes a phase shift
$e^{-i\phi N_a}$ with $N_a=a^\dagger a$, followed by a
displacement. The reference mode $b$ remains unchanged.
At zero phase shift, dual homodyne detection of $Q_a-Q_b$ and
$P_a+P_b$ attains the two-parameter displacement bound~\cite{Genoni2013,Bradshaw2017}.
The two Gaussian outcomes have means $q,p$ and covariance
$[\cosh(2r)-\sinh(2r)\cos\phi]I_2$. Their distribution has zero
first derivative in $\phi$ at zero. Consequently this measurement
cannot give a locally unbiased phase estimate there.

At the origin the phase derivative lies in the sector with
photon-number difference zero. The displacement derivatives lie
in the two sectors with differences $\pm1$. The phase direction is thus
orthogonal to both displacement directions. We find
$J_{\phi\phi}=\sinh^2(2r)$ and $\alpha=1/\cosh(2r)$.
For $W=\diag{w,w,w_\phi}>0$ we obtain the optimal covariance
$C_\star=\diag{e^{-2r},e^{-2r},1/\sinh^2(2r)}$ at the origin in
the order $(p,q,\phi)$ (Supplemental Material).
The four-outcome measurement retains the full displacement
precision while attaining the
single-parameter phase bound~\cite{Anderson2017} on the same copy.

\section{Discussion}

Changing the weight of the squeezing error in our opening example
leaves both the measurement and the estimates optimal. Changing
the relative weights of the two displacement errors requires a
new measurement. The distinction is less apparent in polarimetry,
where the variance whose cost can be varied belongs to a combination
of rotation and birefringence, even though the SLD information
matrix is diagonal.

For one specified weight, semidefinite programming provides a
general method for evaluating the HCRB in finite
dimensions~\cite{Albarelli2019}. For pure states, once the optimal
covariance is known, its active kernels give all the weights for
which the same experiment is optimal. Theorem~\ref{thm:weights}
gives the dimension $d_W$ of this family, or $d_W-1$ at fixed
trace, even for degenerate eigenvalues. For three incompatible parameters
the two constraints needed to attain the HCRB supply the two
generators of the normal cone. Their relative coefficient is the
single freedom left in choosing the weight.

The maximizing matrix alone does not determine whether the
measurement must change. At unit incompatibility two weights can give the same
$Y_\star$ and different optimal covariances (Sec.~\ref{sec:ridge}).
In polarimetry the maximizing axis can rotate at fixed covariance.
The commutator in Eq.~\eqref{eq:weight-commutator} tests a change
of weight using the original maximizer in either case.

All these statements about reusing a measurement are local. Changing
the estimation point changes the state derivatives and can require
a different measurement, even if the weight stays fixed. When
the parameters are initially unknown, a preliminary estimate can
guide the measurement on subsequent copies~\cite{Girotti2024}.

\onecolumngrid
\end{document}